\documentclass[journal=jacsat,manuscript=article]{achemso}
\usepackage[T1]{fontenc}
\usepackage{epstopdf}
\usepackage[normalem]{ulem}
\usepackage{xcolor} % Required for color customization
\usepackage[colorlinks]{hyperref}

\newif\ifcomments\commentstrue

\definecolor{YRblue}{HTML}{1A56DB}

\hypersetup{
    colorlinks=true,
    linkcolor=blue, % Set color for links (change as needed)
    urlcolor=blue, % Set color for URLs (change as needed)
    citecolor=blue, % Set color for citations (change as needed)
}
\AppendGraphicsExtensions{.tif}

\usepackage[version=3]{mhchem} 
 
\author{Muhammad Hassan Shaikh}
\affiliation{Department of Physics, University of Delaware, Newark, DE, 19716, USA}
\email{mhshaikh@udel.edu}

\author{Kenji Watanabe}
\affiliation{National Institute for Materials Science (NIMS), Tsukuba, 305-0047, Japan}
\author{Takashi Taniguchi}
\affiliation{National Institute for Materials Science (NIMS), Tsukuba, 305-0047, Japan}
\author{Chitraleema Chakraborty}
\affiliation{Department of Physics, University of Delaware, Newark, DE, 19716, USA}
\alsoaffiliation{Quantum Science and Engineering Program, University of Delaware, Newark, DE, 19716, USA}
\alsoaffiliation{Department of Material Science and Engineering, University of Delaware, Newark, DE, 19716, USA}
\email{cchakrab@udel.edu}
\phone{+1(302) 831-3251}

\title{\textbf{Optically Tunable Topological States and Exchange Engineering via Charge-Transfer Excitation in a Van der Waals Antiferromagnet CrPS$_4$.}}

\begin{document}

\begin{abstract}
Controlling magnetism with light in two-dimensional van der Waals magnets could enable ultrafast, energy-efficient spintronics. However, selectively writing distinct magnetic phases, such as topological textures for memory and collinear states for logic, within a single material remains an outstanding challenge. Here, we demonstrate deterministic, photon-energy-selective writing of magnetic order in the air-stable antiferromagnet Chromium thiophosphate (\ce{CrPS4}). Its ligand-to-metal charge transfer gap serves as an intrinsic switching threshold: excitation below this gap drives $d$-$d$ transitions to stabilize a lattice of antiferromagnetic skyrmions, while excitation above activates a photo-doping mechanism that renormalizes magnetic exchange and induces a collinear phase. These optically defined states are distinguished through polarization-resolved magneto-optical spectroscopy and probed via a proximal monolayer tungsten diselenide (\ce{WSe2}). By establishing optical selectivity in a single material, our work provides a reconfigurable platform for opto-spintronic circuits where memory and logic functions can be dynamically toggled with light.
\end{abstract}

 
\section{Introduction}
The optical manipulation of magnetic order in antiferromagnetic materials promises to revolutionize information technology by enabling ultra-fast, low-power device operations\cite{xiong_antiferromagnetic_2022,dal_din_antiferromagnetic_2024,baltz_emerging_2024, baltz_basics_2023,rahman_recent_2021,olsen_antiferromagnetism_2024}. Two-dimensional van der Waals magnets provide an ideal platform for this pursuit, offering pristine interfaces and tunable electronic correlations\cite{rahman_recent_2021,olsen_antiferromagnetism_2024}. Although progress has been made in optically switching uniform magnetic states\cite{kimel_optical_2024}, achieving selective control, where distinct magnetic phases such as topological spin textures and collinear states can be written on demand within a single material, remains a critical challenge for developing multifunctional spintronic circuits.

Here, we demonstrate the selective and reversible control of the two separate magnetic ground states through photon-energy by modifying the local exchange interaction. This can be achieved in the air-stable A-type antiferromagnet \ce{CrPS4}\cite{airstable,metamagnetic}. We show that its ligand-to-metal charge transfer (LMCT) gap \cite{lee_structural_2017,sternemann_momentum-resolved_2025, buccoliero_ligand_2026}acts as an intrinsic energy threshold, bifurcating the optical response to allow deterministic access to two disparate magnetic ground states. By tuning the pump photon energy across this resonance, we selectively engineer either a lattice of topological spin textures or a reoriented collinear antiferromagnetic phase.

Excitation below the LMCT gap resonantly drives localized \(d\text{--}d\) transitions\cite{lee_structural_2017,sternemann_momentum-resolved_2025,buccoliero_ligand_2026}, stabilizing a lattice of antiferromagnetic skyrmions. These topological quasiparticles are immune to external magnetic fields and produce no stray fields, making them prime candidates for ultra-dense, energy-efficient, and topologically protected memory\cite{baltz_basics_2023}. In stark contrast, excitation above the LMCT gap activates a photo-doping mechanism that dynamically renormalizes the exchange interaction, driving a phase transition to a collinear, in-plane AFM state optimized for ultra-fast terahertz dynamics and efficient spin-orbit torque switching in logic devices\cite{diederich_tunable_2023,bae_exciton-coupled_2022,cham_exchange_2024}.

We unambiguously distinguish these phases through temperature- and magnetic-field-dependent polarization-resolved optical spectroscopy. The magnetic transition is further corroborated by the excitonic photoluminescence response of a proximal monolayer \ce{WSe2} in a van der Waals heterostructure, which serves as an interfacial detector for these two disparate states in \ce{CrPS4}. Our work establishes photon energy as a powerful, selective knob for magnetic control and positions \ce{CrPS4} as a single, reconfigurable platform for opto-topological spintronics, where memory and logic functionalities can be integrated and optically toggled at the nanoscale.

\section{Results and discussion}

\begin{figure}[!ht]
    \centering
    \includegraphics[width=0.99\textwidth]{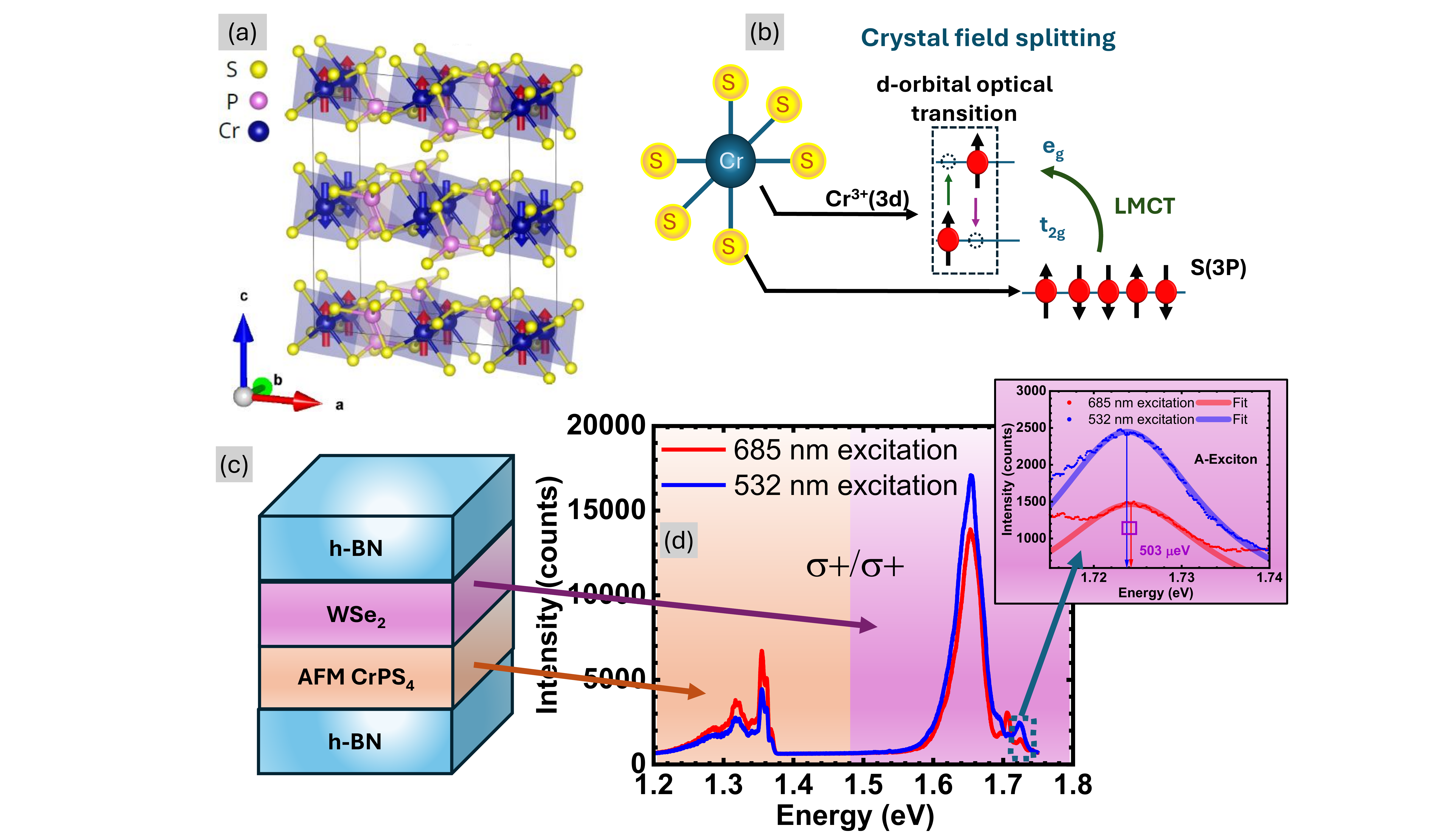}
    \caption{(a) Crystal structure of \ce{CrPS4}, where each Cr atom is octahedrally coordinated by six sulfur atoms, forming \ce{CrS6} chains along the \textbf{b}-axis. These chains are connected along the \textbf{a}-axis through phosphorus atoms. (b) Schematic illustrating the two distinct optical absorption pathways in \ce{CrPS4} arising from ligand-field perturbation. (c) Schematic of the encapsulated van der Waals heterostructure composed of \ce{CrPS4} and \ce{WSe2}. (d) PL spectra of the \ce{CrPS4}/\ce{WSe2} heterostructure recorded under two different excitation energies, corresponding to the two absorption bands depicted in (b). The inset shows a zoomed-in view of the A-exciton transition in \ce{WSe2}, with Lorentzian fitting.}
\end{figure}

In this work, we study the effect of excitation photon energy on the magnetic ground state of the van der Waals magnet \ce{CrPS4}. \ce{CrPS4} is an A-type antiferromagnetic (AFM) material, meaning each layer is ferromagnetic (FM) and couples antiferromagnetically with neighboring layers (Figure 1a). \ce{CrPS4} has a Néel temperature ($T_N$) of approximately 37~K for its AFM ground state and a critical temperature ($T_C$) of about 25~K for long-range FM order within each layer\cite{airstable,metamagnetic,fas_direct_2025}. The crystal structure of \ce{CrPS4} is monoclinic, with each Cr atom octahedrally coordinated by six sulfur atoms, forming \ce{CrS6} chains along the \textbf{b}-axis. These chains are connected along the \textbf{a}-axis via phosphorus atoms\cite{airstable,metamagnetic,buccoliero_ligand_2026,fas_direct_2025,shaikh_magnetic_2025} (Figure 1a,b). Recent studies show that the octahedral coordination splits the Cr $d$-orbitals into a ground state $t_{2g}$ and an excited state $e_g$ via ligand-field perturbation, which governs the optical transitions in \ce{CrPS4}\cite{lee_structural_2017,sternemann_momentum-resolved_2025, buccoliero_ligand_2026}. Previous absorption studies of bulk \ce{CrPS4} show two absorption peaks: a low-energy peak near 1.7~eV (730~nm) corresponding to $d$-$d$ optical transitions, and a high-energy peak near 2.9~eV (428~nm) corresponding to the ligand-to-metal charge transfer (LMCT) gap, with a band edge close to 2~eV (620~nm)\cite{lee_structural_2017,buccoliero_ligand_2026}. Both absorption features are illustrated schematically in Figure 1b.

We fabricated a heterostructure consisting of bulk \ce{CrPS4} and monolayer \ce{WSe2}, encapsulated on both sides with hexagonal boron nitride (h-BN) using a dry transfer technique\cite{shaikh_bridging_nodate}. Details of the heterostructure preparation are provided in the Methods section. A schematic of the heterostructure is shown in Figure 1c. This heterostructure enables dual optical readout of magnetism. The degree of circular polarization of the optical transitions in \ce{CrPS4} directly probes its bulk magnetic structure, while \ce{WSe2} detects the surface-layer magnetic state via type-II band alignment and spin-polarized charge transfer at the interface through magnetic proximity interaction (MPI) (Supplementary Figure S4)\cite{shaikh_magnetic_2025,chakraborty2024flatland}.

We performed co-polarization-resolved PL measurements on the \ce{CrPS4}/\ce{WSe2} heterostructure at 1.8~K. The sample was excited with circularly polarized light ($\sigma^+$ or $\sigma^-$), and the same polarization component was detected. Two excitation wavelengths were used: 685~nm, which lies near the peak of the $d$-$d$ optical transition, and 532~nm, which is close to the LMCT absorption peak. The $\sigma^+/\sigma^+$ PL spectra from the heterostructure under both excitations are presented in Figure~1d. The features between 1.2--1.36~eV originate from $d$-$d$ transitions in \ce{CrPS4}, while those between 1.55--1.75~eV arise from optical transitions in monolayer \ce{WSe2}. Within the \ce{WSe2} region, the low-energy (LE) excitonic peak near 1.655~eV is attributed to impurities, inhomogeneities, and defects; the peak near 1.725~eV corresponds to the A-exciton (a band-to-band transition); and a localized excitonic peak appears near 1.705~eV\cite{shaikh_magnetic_2025,kim2022photoluminescence}. Zoomed-in views of Figure~1d focusing on each optical transition are shown in Supplementary Figure S1. Notably, the A-exciton energy in \ce{WSe2} is redshifted by approximately $500~\mu$eV when the heterostructure is excited with 532~nm light compared to 685~nm excitation (inset of Figure 1d). This behavior is consistent with the $\sigma^-$ excitation/detection configuration (Supplementary Figure~S3).

\subsection{Temperature-dependent evidence of distinct magnetic ground states}

\begin{figure}[!ht]
    \centering
    \includegraphics[width=0.99\textwidth]{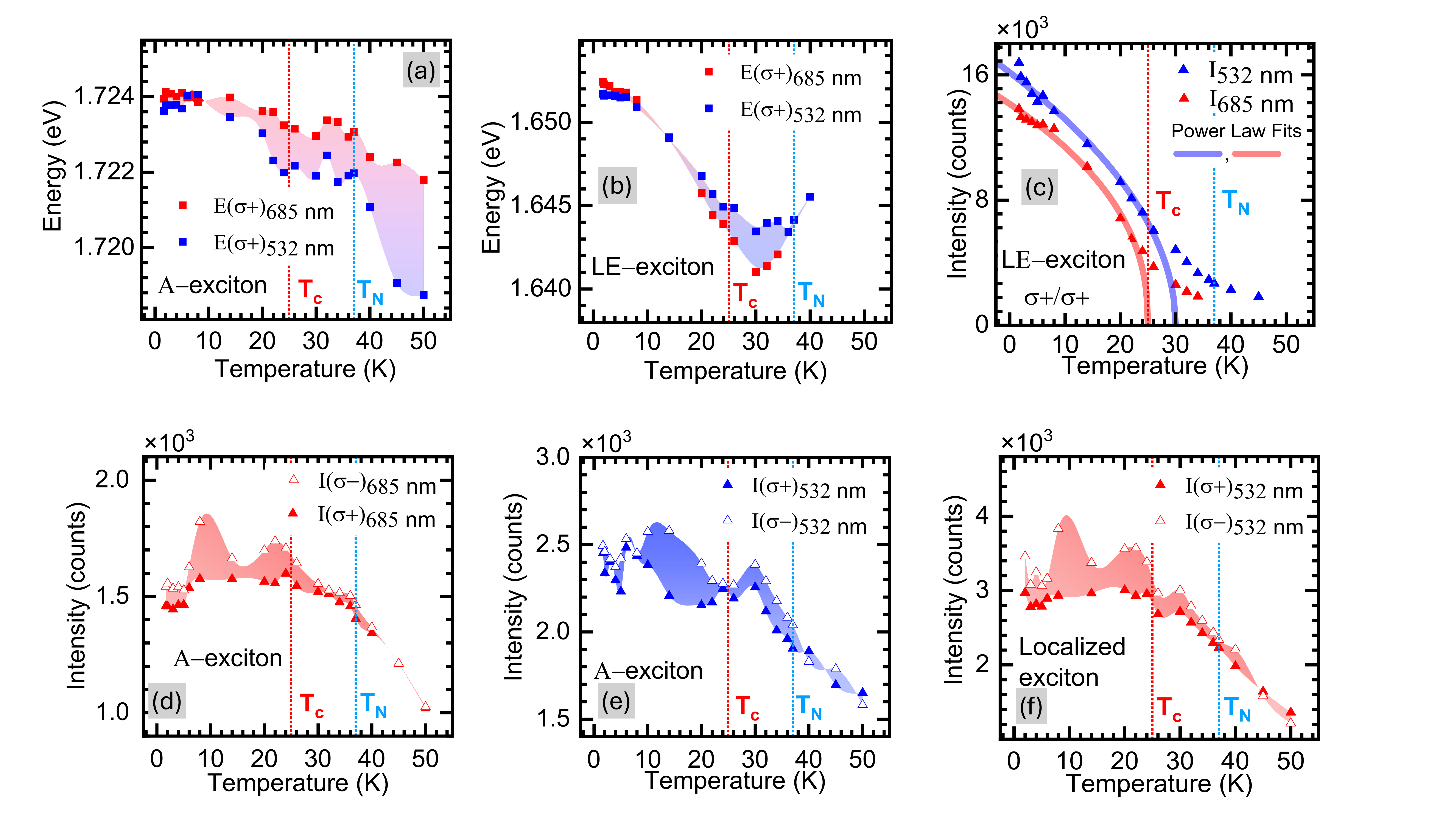}
    \caption{\textbf{Temperature-dependent PL measurements of a heterostructure under two different excitations (below and above the LMCT gap):} (a) and (b) show the peak energy for one of the PL polarizations of the A-exciton and the LE-exciton of \ce{WSe2} as a function of temperature, respectively. (c) Peak intensity with power law fits of the LE-exciton as a function of temperature. (d) and (e) Peak intensity of both polarizations ($\sigma^+$ and $\sigma^-$) of the A-exciton under 685 nm and 532 nm excitation, respectively. (f) Peak intensity of both polarizations ($\sigma^+$ and $\sigma^-$) of the localized exciton under 685 nm excitation.}
\end{figure}
To determine whether the energy shift is due to higher-energy phonon modes in \ce{WSe2}\cite{paradisanos_efficient_2021} or to changes in the magnetic structure of \ce{CrPS4}, we performed temperature-dependent PL measurements on the \ce{CrPS4}/\ce{WSe2} heterostructure. Prior studies have shown that the excitonic resonances of single-layer transition metal dichalcogenides (TMDCs) in a van der Waals magnetic heterostructure are affected differently by magnetic substrates with different structures and change abruptly near the magnetic phase-transition temperature\cite{zhao2024interlayer}. If there is no change in the magnetic structure, the peak energy of the excitonic transition under both excitations should follow the same temperature trend. We performed temperature-dependent PL measurements on the heterostructure, focusing on \ce{WSe2} under both excitation energies (Figure~2). The N\'{e}el and critical temperatures of \ce{CrPS4} are marked in each measurement as $T_N$ and $T_C$, respectively, to provide insight into the temperature evolution of excitonic transition in \ce{WSe2} due to \ce{CrPS4} magnetic states. Individual optical transitions in the PL spectra were fitted using Lorentzian functions. The peak energy of the A-exciton in the $\sigma^+/\sigma^+$ configuration under both excitations is shown in Figure~2a. The raw temperature-dependent PL of \ce{WSe2} from the heterostructure is shown in Supplementary Figure~S2.

We observe that the temperature dependence of the A-exciton differs between the two excitation wavelengths (Figure~2a). The magnitude of the energy shift above $T_N$ from 50 to 37 K is $\sim3.23$ meV for 532~nm excitation while for 685~nm excitation it is $\sim1.28
$ meV. We also observed a different magnitude of the energy shift below $T_C$ from 26 to 8 K: $\sim1.87$ meV for 532~nm excitation while for 685~nm excitation it is $\sim0.7$ meV (Figure~2a), a trend also reflected in its derivative as a function of temperature (Supplementary Figure~S7). This distinct temperature-dependent behavior is also observed for the LE-exciton in \ce{WSe2} (Figure~2b, Supplementary Figure~S7). Additionally, we observe the deviation in the power law behavior of the peak intensity of the LE-exciton near the phase-transition temperatures (Figure~2c, Supplementary Figure~S2). The peak intensity of the LE exciton follows a power law up to 25 K ($\sim T_C$) for 685 nm excitation, while for 532 nm excitation it follows a power law up to 30 K ($> T_C$) (Figure~2c).

We next examined the polarization gap between the $\sigma^+/\sigma^+$ and $\sigma^-/\sigma^-$ components of the A-exciton (Figure~2d,e) due to type-II band alignment\cite{shaikh_magnetic_2025, chen_layer-resolved_2025} (Supplementary Figure S4) as a function of temperature. Below 10~K, the A-exciton exhibits a nearly constant, robust polarization gap under 685~nm excitation (Figure~2d, highlighted in red), whereas the gap is negligible under 532~nm excitation (Figure~2e, highlighted in blue). Above 10~K, the polarization gap increases in both cases, likely due to enhanced spin fluctuations in \ce{CrPS4}, as previously observed with NV-magnetometry near these temperatures\cite{huang_others_2023}. The temperature-dependent polarization gap of the localized exciton under 685~nm excitation (Figure~2f) follows the same trend as that of the A-exciton under the same excitation (Figure~2d). However, the polarization gap nearly closes above $T_N$ for both excitation conditions, likely due to the phase transition behavior of \ce{CrPS4} from AFM to paramagnet (Figure~2d--f).

Because all measurements were performed at the same location, they should exhibit the same temperature dependence near the phase-transition temperatures regardless of whether the excitation is below or above the LMCT gap. The same behavior was observed at multiple positions on the heterostructure. To rule out effects from different magnetic domain configurations\cite{wang_configurable_2025}, all measurements shown in Figure~2 were performed after field-cooling the sample: a field of 0.1~T was applied at 60~K, the temperature was then lowered to 1.8~K, and temperature-dependent measurements were subsequently carried out while warming back up. Hence, the observed differences are attributed to changes in the magnetic structure when the heterostructure is excited 
 below and above the LMCT gap.

The observed change in the magnetic structure due to different laser excitation energy can be attributed to a change in the doping mechanism of \ce{CrPS4}. When exciting the heterostructure above the LMCT gap, the photo-doping mechanism is initiated by transferring charges from the $S(3p)$ bands to the Cr $3d(e_g)$ state (Figure 1b). This doping can modify the exchange interaction, resulting in a change in the magnetic structure. Such doping-dependent magnetic changes have been 
previously observed in  other materials\cite{gao_photoexcitation_2023,liu_light-tunable_2020,kim_exploitable_2020,zhang2020gate,jiang_controlling_2018,huang_electrical_2018}.
\subsection{Magnetic-Field dependent response of photo-doping induced altered magnetic states }
To gain deeper insight into the altered magnetic structure, we performed magnetic field-dependent polarization-resolved PL at 1.8~K under two excitation energies: below (685~nm) and above (532~nm) the LMCT gap. We first conducted a magnetic field sweep under 685~nm excitation (Supplementary Figure S5), performing a forward sweep from $+9$~T to $-9$~T followed by a backward sweep from $-9$~T to $+9$~T. We then calculated the degree of circular polarization $\rho$ as a function of the magnetic field, defined as:

\begin{equation}
\rho = \frac{I(\sigma^+/\sigma^+)-I(\sigma^-/\sigma^-)}{I(\sigma^+/\sigma^+)+I(\sigma^-/\sigma^-)} .
\end{equation}

The $\rho$ values of \ce{CrPS4} and the LE-exciton of \ce{WSe2} follow opposite trends as a function of out-of-plane magnetic field (Supplementary Figure S5) due to type-II band alignment and subsequent spin-polarized charge transfer within the \ce{CrPS4}/\ce{WSe2} heterostructure (Supplementary Figure S4), as expected and consistent with prior studies\cite{shaikh_magnetic_2025}.

\begin{figure}[!ht]
    \centering
    \includegraphics[width=0.9\textwidth]{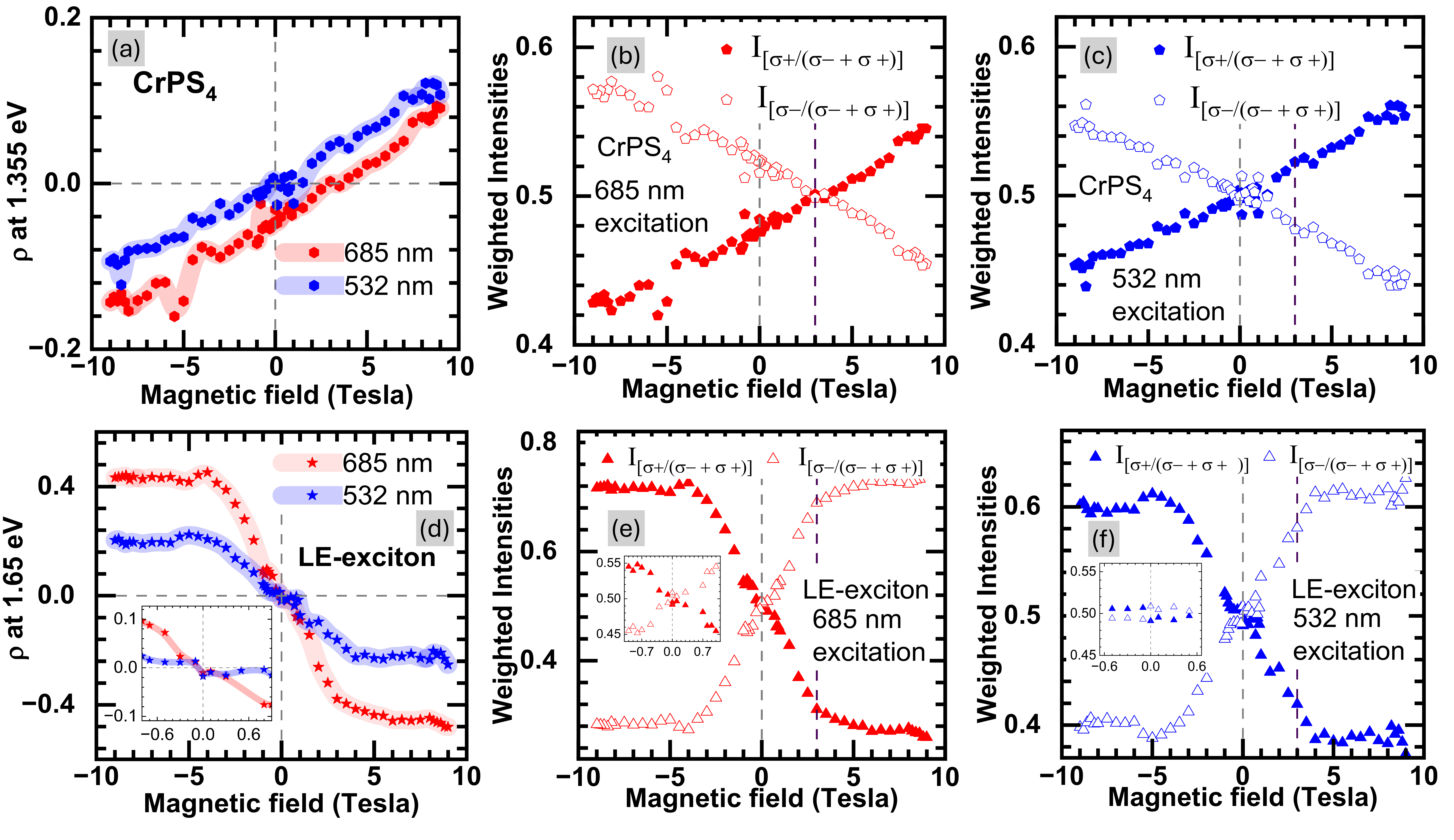}
    \caption{\textbf{Magnetic field-dependent PL measurements under two different excitations (below and above the LMCT gap):} (a) Degree of circular polarization of \ce{CrPS4} as a function of magnetic field for the encapsulated \ce{CrPS4}/\ce{WSe2} heterostructure under two different excitations from the same point. (b) and (c) show the weighted intensities of \ce{CrPS4} from (a) under 685 nm and 532 nm excitation, respectively. (d) Degree of circular polarization of the LE-exciton in \ce{WSe2} as a function of magnetic field for the encapsulated \ce{CrPS4}/\ce{WSe2} heterostructure under two different excitations from the same point. The inset in (d) shows the changes in a low-field regime, corresponding to the A-type AFM regime in \ce{CrPS4}. (e) and (f) show the weighted intensities of the LE-exciton in \ce{WSe2} from (d) under 685 nm and 532 nm excitation, respectively. The insets in (e) and (f) focus on a low-field regime, corresponding to the A-type AFM regime in \ce{CrPS4}.}
\end{figure}

We then compared the magnetic sweep measurements at the same location using excitation below (685~nm) and above (532~nm) the LMCT gap to observe how the magnetic structure changes after initiating the photo-doping mechanism in \ce{CrPS4} (Figure 3). Figure 3a shows $\rho$ for \ce{CrPS4} as a function of magnetic field during the backward sweep under the two excitation energies. We observe distinct $\rho$ behavior between excitations below and above the LMCT gap. Because the degree of circular polarization is a direct measure of magnetization in \ce{CrPS4}, as previously demonstrated by SQUID magnetometry\cite{fas_direct_2025}, the differing $\rho$ behavior in Figure 3a supports the conclusion that photo-doping modifies the magnetic structure of \ce{CrPS4}.

To determine the type of magnetic structure present under each excitation condition, we measured the weighted intensities of each polarized transition in \ce{CrPS4}. Figure 3b shows the weighted intensities for excitation below the LMCT gap, while Figure 3c shows those for excitation above the gap. \ce{CrPS4} exhibits three magnetic phase transitions: between $-0.7$ and $+0.7$~T it is in an A-type AFM state; above $\pm 0.7$~T it enters a spin-flop/C-AFM state; and above $\pm 8.5$~T it reaches a spin-flip state, as described in prior magnetometry studies\cite{metamagnetic}. In the A-type AFM regime, the weighted intensities would be expected to remain constant until the spin-flop transition. However, under 685~nm excitation, although $\rho$ is non-zero but nearly constant (Figure 3a, Supplementary Figure S5), the weighted intensities vary (Figure 3b). In contrast, under 532~nm excitation, $\rho$ is close to zero (Figure 3a), and the weighted intensities remain constant (Figure 3c). This behavior can be understood in light of recent third-harmonic-generation studies that revealed a spin-spiral/skyrmion texture in \ce{CrPS4}\cite{huang_observation_2025}. The variation in Figure 3b likely reflects competing interlayer exchange interactions, which produce a spin-spiral structure. This structure yields a net out-of-plane magnetization, resulting in a non-zero linear change in the A-type AFM regime of \ce{CrPS4}. The applied magnetic field modifies these competing exchange interactions, stabilizing an out-of-plane spiral structure that evolves into a robust AFM state between $2.5$ and $3.5$~T (Figure 3 b,c). In this range, the weighted intensities become equal (Figure 3b) and $\rho$ drops nearly to zero (Figure 3a, 685~nm excitation). Above $3.5$~T, the system enters the spin-flop state, which tilts the opposite magnetic moments further out of the plane, leading to a linear change in the weighted intensities in the opposite direction. In contrast, the near-zero $\rho$ (Figure 3a, 532~nm excitation) and constant weighted intensities in Figure 3c result from the photo-doping mechanism: LMCT charge transfer stabilizes the interlayer exchange interaction, preserving a robust A-type AFM structure between $-0.7$ and $+0.7$~T. This robust A-type AFM structure shows equal weighted intensities for both circular polarization states and a $\rho$ close to zero, increasing only upon entering the spin-flop/C-AFM regime.

Our comprehensive temperature-dependent and field-dependent polarization-resolved studies demonstrate that \ce{CrPS4} can host two distinct magnetic states, spin-spiral and robust A-type AFM, which can be selectively switched using the excitation photon energy.

\subsection{\ce{WSe2} as a probe of changes in the interfacial magnetic state}

To gain deeper insight into the robust magnetic state induced by LMCT excitation, we compare the behavior of $\rho$ from the LE-exciton of \ce{WSe2} as a function of magnetic field for excitations below and above the LMCT gap (Figure 3d). We find that $\rho$ is stronger when exciting the heterostructure below the LMCT gap than above it, with a difference reaching $\sim20\%$. Notably, when exciting above the LMCT gap, $\rho$ remains nearly constant within the A-type AFM regime and increases only upon entering the spin-flop state above $\pm 1$~T. In contrast, under excitation below the LMCT gap, $\rho$ increases linearly (inset of Figure 3d). This trend is also visible in the weighted intensities of the LE-exciton within the A-type AFM regime (Figure 3e,f), where the weighted intensities under excitation below the LMCT gap increase linearly (inset of Figure 3e). In contrast, the weighted intensities remain constant under excitation above the LMCT gap (inset of Figure 3f).

The $\rho$ of the LE-exciton is governed by spin-polarized charge transfer at the interface, enabled by the type-II band alignment predicted by density functional theory~\cite{shaikh_magnetic_2025,chen_layer-resolved_2025}. Depending on the surface-layer spin structure of \ce{CrPS4}, electrons of a given spin can transfer from \ce{WSe2} to \ce{CrPS4}, while opposite-spin electrons are blocked. This creates a spin imbalance in \ce{WSe2} that modifies the polarized transition and hence $\rho$ (Supplementary Figure S4). The nearly constant, near-zero $\rho$ observed under excitation above the LMCT gap indicates that charge transfer loses its spin polarization in the A-type AFM state. Conversely, under excitation below the LMCT gap, spin-polarized charge transfer remains active, leading to increasing $\rho$ in the A-type AFM regime due to spin-spiral/skyrmion textures. The absence of spin-polarized charge transfer at the \ce{CrPS4}/\ce{WSe2} interface suggests that photo-doping modifies the exchange interaction, which also rotates the N\'{e}el vector from out-of-plane to in-plane, consistent with theoretical predictions for photo-doped monolayer \ce{CrI3}\cite{kim_exploitable_2020}.

Further support for distinct magnetic structures under the two excitation conditions comes from the differing Zeeman-splitting behavior of the LE-exciton (Supplementary Figure S8) and the asymmetric behavior of energy shift and Zeeman splitting of the A-exciton (Supplementary Figure S6). The asymmetric Zeeman splitting behavior of A-excitons and LE-excitons suggests a change in the effective $g$-factor due to the different magnetic structures of \ce{CrPS4} resulting from below- and above-gap excitation energies\cite{roberto_de_toledo_interplay_2025,shayan_magnetic_2019, shaikh2026anomalous}. Our comprehensive study of excitonic transitions in \ce{WSe2} within the \ce{CrPS4}/\ce{WSe2} heterostructure thus confirms that two distinct magnetic structures in \ce{CrPS4} can be optically selected via exchange engineering tuned by photon energy. Moreover, we demonstrate how the spin-polarized charge-transfer channel in \ce{WSe2} can be used to distinguish between these magnetic states. The ability to control the degree of circular polarization by $>20\%$ through photon-energy selection offers promising potential for next-generation ultrafast spintronic and logic devices.

\begin{figure}[!ht]
    \centering
    \includegraphics[width=0.9\textwidth]{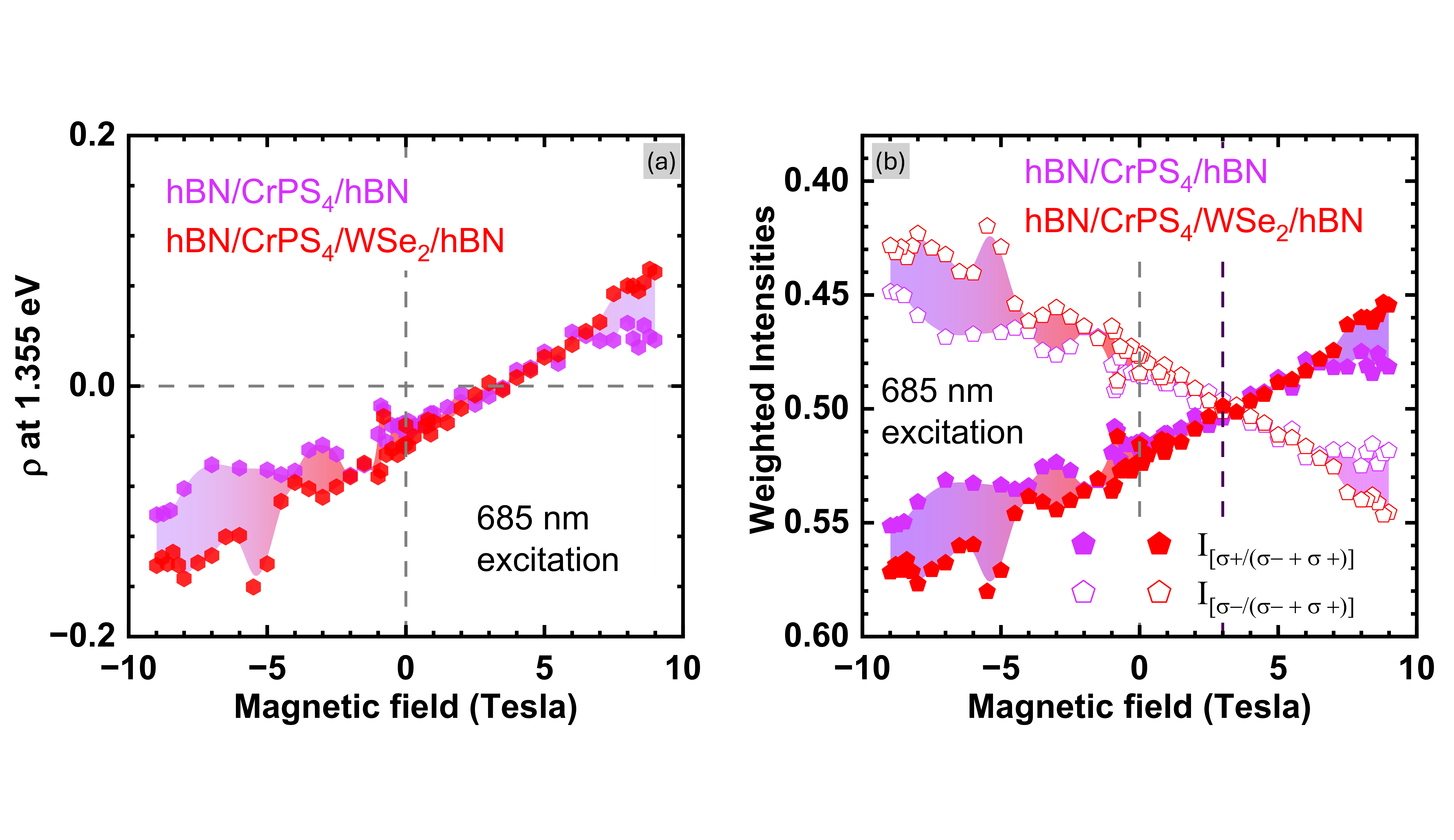}
    \vspace{-20 pt}
    \caption{(a) Degree of circular polarization of \ce{CrPS4} as a function of magnetic field for the encapsulated \ce{CrPS4} and \ce{CrPS4}/\ce{WSe2} heterostructures under 685 nm excitation. (b) Weighted intensities of \ce{CrPS4} from (a) under 685 nm excitation.}
\end{figure}

To disentangle whether the change in magnetic structure arises purely from LMCT in \ce{CrPS4} or also involves spin‑polarized charge transfer from \ce{WSe2}, we compared $\rho$ for encapsulated \ce{CrPS4} with and without \ce{WSe2} under below LMCT gap excitation (Figure 4a). A slight difference in $\rho$ is observed between $-5$ and $+5$~T, with a larger difference beyond this range. However, the weighted intensities (Figure 4b) follow similar trends, although with different magnitudes. This suggests that the spin‑spiral/skyrmion state observed in the PL of \ce{CrPS4} originates primarily from competing exchange interactions, which are further modified by spin‑polarized charge transfer. Such modification of exchange interactions by adjacent \ce{WSe2} has also been reported in previous studies of \ce{CrI3}/\ce{WSe2} heterostructures\cite{zhang2020gate}.

\section{Conclusion}\label{sec2}
We have demonstrated that the magnetic ground state of the van der Waals antiferromagnet \ce{CrPS4} can be selectively and reversibly controlled through photon-energy via exchange engineering. By tuning the excitation across the LMCT gap, we bifurcate the magnetic response into two distinct regimes. Excitation below the LMCT gap (685~nm) resonantly drives localized $d$--$d$ transitions, stabilizing a lattice of antiferromagnetic skyrmions or spin-spiral textures through competing interlayer exchange interactions. In contrast, excitation above the LMCT gap (532~nm) activates a photodoping mechanism that engineers the interlayer exchange, locking the system into a robust, collinear A-type AFM state with in-plane Néel order.

These optically accessible magnetic phases were unambiguously distinguished via temperature- and magnetic-field-dependent polarization-resolved photoluminescence, complemented by interfacial sensing in \ce{CrPS4}/\ce{WSe2} heterostructures. The $>20\%$ tunability in the degree of circular polarization, together with the contrasting Zeeman splitting and exciton-energy shifts in \ce{WSe2}, confirms that photon energy acts as a selective switch between topologically non-trivial and collinear magnetic orders.

Our findings establish \ce{CrPS4} as a single, reconfigurable material platform for opto-topological spintronics, wherein memory (skyrmion) and logic (collinear AFM) functionalities can be integrated and optically toggled at the nanoscale. This work opens a pathway toward ultrafast, low-power, and topologically protected magnetic devices by leveraging charge-transfer excitations as a powerful knob for exchange engineering.
% Experimental section

\section{Methods} \label{sec3}
\subsection{Heterostructure preparation} \label{subsec1}
Bulk crystals of \ce{CrPS4}, \ce{WSe2}, and hexagonal boron nitride (h-BN) were mechanically exfoliated using a low-residue tape. The flakes were further thinned by repeated exfoliation and subsequently transferred onto polydimethylsiloxane (PDMS) stamps. Thin \ce{CrPS4} and h-BN flakes were identified using an optical microscope, while monolayer \ce{WSe2} flakes were identified by optical contrast and further confirmed by Raman and photoluminescence (PL) spectroscopy. The heterostructure was assembled by sequentially stacking the flakes onto a Si/SiO$_2$ substrate using a PDMS-based dry transfer technique.   

\subsection{Magneto-photoluminescence} \label{subsec2}
Magneto-photoluminescence measurements were performed by positioning the sample inside an Attocube-2100 cryostat equipped with a superconducting magnet in Faraday geometry, with a magnetic field range up to $\pm 9$~T. The cryostat is equipped with a confocal microscope head for polarization-resolved photoluminescence measurements as a function of magnetic field and temperature. A cryostat objective with a numerical aperture (NA) of 0.82 was used to excite the sample with 532~nm and 685~nm continuous-wave lasers, providing spot sizes of approximately 791.5~nm and 1019~nm, respectively. Circularly polarized light ($\sigma^+$ and $\sigma^-$) was generated and detected using a combination of a linear polarizer and a quarter-wave plate from Thorlabs. The emitted light was collected through the microscope's collection arm, coupled into a fiber-optic cable, and directed to the entrance port of a triple-grating Teledyne HRS-750 imaging spectrometer with a focal length of 750~mm. The collimated light was diffracted by the grating and detected by a nitrogen-cooled CCD camera with a $1340 \times 400$ pixel array, enabling precise spectral measurements.

\section{Acknowledgements}
This research was partially supported by the National Science Foundation (NSF) through the University of Delaware (UD) Materials Research Science and Engineering Center (MRSEC) Seed Award program (DMR-2011824). M.H.S. and C.C. acknowledge partial support from NSF Award OIA-2217786. The authors thank Xi Wang from the Department of Materials Science and Engineering, University of Delaware, for providing access to their transfer station and room-temperature PL and Raman measurement setup. The authors thank Yi Ji from the Department of Physics and Astronomy, University of Delaware, for providing access to their optical microscope.

\section{Data Availability Statement}
The data that support the findings of this study are available from the corresponding author upon reasonable request.

\bibliography{acs-achemso.bib}

\end{document}